\documentclass[aps,prl,reprint,longbibliography,superscriptaddress,floatfix]{revtex4-2}
\usepackage{amsmath,amssymb,bm,graphicx,booktabs}
\usepackage[colorlinks=true,citecolor=blue,urlcolor=blue,linkcolor=blue]{hyperref}
\newcommand{\U}{\mathcal U}

\newcommand{\ind}{\mathbf1}
\pdfmapfile{+cmextra.map}
\pdfmapfile{+latxfont.map}\pdfmapfile{+symbols.map}

\begin{document}

\title{Topological Reconnections and Directional Scaling of Complex Mobility Contours}
\author{Xiang-Ping Jiang}
\affiliation{School of Physics, Hangzhou Normal University, Hangzhou, Zhejiang 311121, China}
\author{Kaiyuan Cao}
\affiliation{College of Physics Science and Technology, Yangzhou University, Yangzhou 225002, China}
\author{Lijiong Shen}
\affiliation{School of Physics, Hangzhou Normal University, Hangzhou, Zhejiang 311121, China}
\author{Hongsheng Hou}
\affiliation{School of Physics, Hangzhou Normal University, Hangzhou, Zhejiang 311121, China}
\author{Lei Pan}
\email{panlei@nankai.edu.cn}
\affiliation{School of Physics, Nankai University, Tianjin 300071, China}
\date{\today}

\begin{abstract}
Mobility edges separate localized and extended states in Hermitian
systems, while their non-Hermitian counterparts extend into complex
mobility contours in the complex-energy plane. However, the topology
of these contours does not necessarily determine the localization
properties of the underlying spectrum. Here we develop a unified
polynomial framework for mobility contours in reciprocal
non-Hermitian mosaic chains with quasiperiodic modulation of either
onsite energies or hopping amplitudes. We show that polynomial
critical values govern contour reconnections, while their local
degrees determine both the changes in contour connectivity and
the directional scaling of the Lyapunov bound. In particular,
two quadratic contacts and a single cubic contact produce the
same transition from one loop to three, but exhibit distinct
cubic and sixth-order growth along selected directions. We further
establish the spectral accessibility of these reconnections:
the onsite contacts considered here are rigorously excluded from
the spectrum, whereas the central bond contact belongs to it.
For the latter, we derive an exact angular criterion for quartic
scaling along spectral sequences. These results connect polynomial
topology, directional scaling, and spectral support within a
common description of non-Hermitian localization.
\end{abstract}

\maketitle

\emph{Introduction.---} A mobility edge separates eigenstates with
different localization properties and provides a central concept
in the study of Anderson localization~\cite{evers2008anderson}.
In one-dimensional quasicrystals, energy-dependent localization
can arise from longer-range hopping~\cite{biddle2010predicted,biddle2011localization,deng2019one,gopalakrishnan2017self},
bichromatic potentials~\cite{li2017mobility}, or deformations
of the onsite modulation~\cite{ganeshan2015nearest,wang2021duality,vu2023generic}.
Photonic experiments have probed localization and mobility edges
in one and two dimensions~\cite{lahini2009observation,chang2025observation,wu2026observation},
while ultracold atomic systems provide access to both single-particle
localization and interaction effects~\cite{luschen2018single,an2021interactions}.
Dynamical measurements offer complementary signatures of these
transitions~\cite{xu2020dynamical}. The boundaries can also separate
critical from localized states~\cite{wang2025family,liu2022anomalous,goncalves2023critical,duncan2024critical},
with exact mobility edges and broader classifications of extended,
critical, and localized phases established in recent
work~\cite{zhou2023exact,zhou2026fundamental,wei2026seven,hu2026observation}.

In non-Hermitian systems, eigenenergies extend into the complex plane,
and mobility edges can develop into closed or open mobility contours.
Localization transitions have been studied in connection with symmetry
breaking~\cite{hatano1996localization,longhi2019topological,longhi2019metal,bender1998real,liu2020non,liu2021exact},
although real-to-complex spectral transitions also occur without
parity-time symmetry~\cite{liu2022real}. Exact localization thresholds
are now known for non-Hermitian chains~\cite{liu2020generalized,jiang2024exact1,jiang2025generic},
coupled chains~\cite{wang2025exact1}, and continuous
potentials~\cite{jiang2025localization}. Their complex-energy boundaries
include mobility rings~\cite{li2024ring,wang2024exact}, lines in
flat-band systems~\cite{pang2025exact}, and mobility
arcs~\cite{zhong2026measure}, with related structures in non-Abelian
and decorated Lieb lattices~\cite{chen2025mobility,tao2026rings}.
Competing localization channels can further select different portions
of these boundaries~\cite{shao2026complex}. However, how contour
reconnections relate to local Lyapunov scaling and the spectral support
remains unclear. The same transition from one loop to three can arise
from distinct critical-point configurations, producing different
directional scaling laws. Moreover, a geometric contact need not belong
to the spectrum, and spectral sequences approaching an accessible
contact may not sample the directions associated with higher-order
scaling. These distinctions are essential for connecting contour
topology to physical localization transitions.

Here we develop a unified polynomial description of mobility
contours in reciprocal non-Hermitian mosaic chains with quasiperiodic
modulation of either hopping amplitudes or onsite energies.
The clean intervals between modulated sites reduce the microscopic
transfer problem to polynomial maps whose inverse images of a circle
or an ellipse determine the mobility contours. We show that the
local degree of a critical contact controls both its contribution
to the change in contour connectivity and the generic directional
power of the Lyapunov bound. In particular, two quadratic contacts
and a single cubic contact can produce the same transition from
one loop to three, but exhibit different higher-order growth along
selected directions. We further establish rigorous spectral
exclusion for the onsite contacts and spectral inclusion for the
central bond contact. For the latter, an exact angular criterion
determines the conditions under which spectral sequences can
recover the quartic Lyapunov coefficient. These results connect
polynomial topology, directional scaling, and spectral accessibility
within a common framework for non-Hermitian localization.

\begin{figure*}[t]
\centering
\includegraphics[width=.92\linewidth]{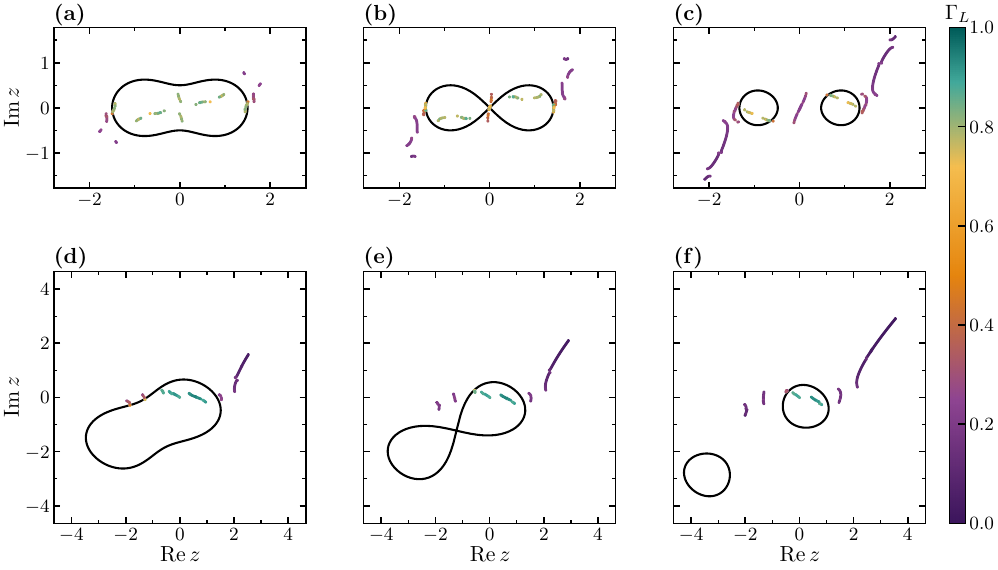}
\caption{Complex-energy spectra of periodic mosaic chains with
$M=2584$ cells. (a)--(c) Bond modulation with $\kappa=4$ and
$\lambda_c=1$. (d)--(f) Onsite modulation with $\kappa=2$,
$a=1/2$, and $\lambda_c=\sqrt{3}$. From left to right,
$\lambda/\lambda_c=0.8,1,1.3$. Eigenstates are colored according
to $\Gamma_L=-\ln I_2/\ln L$, where $I_2$ is the inverse
participation ratio of the normalized right eigenstate. Black
curves indicate the polynomial mobility contours $\mathcal C_\nu$.
The quasiperiodic frequency and phase are
$\Omega=(\sqrt{5}-1)/2$ and $\vartheta=0$, respectively, with
$\chi=\gamma=\pi/4$.}
\label{fig:spectra}
\end{figure*}

\emph{Models and polynomial reduction.---} We consider two reciprocal
non-Hermitian mosaic chains described by
\begin{equation}
 t_n\psi_{n+1}+t_{n-1}\psi_{n-1}+V_n\psi_n=z\psi_n,
 \label{eq:H}
\end{equation}
where energies are measured in units of the uniform hopping $J$,
$z=E/J$, and the same complex hopping acts in both directions.
Starting from uniform hopping and zero onsite potential, we
introduce one quasiperiodically modulated coefficient per cell.
For the bond model ($b$, $\kappa\geq2$),
$t_{m\kappa}=2\lambda e^{i\chi}\cos\theta_m$, whereas for the
onsite model ($s$, $\kappa\geq1$),
$V_{m\kappa}=\lambda e^{i\gamma}\cos\theta_m/
(1-a\cos\theta_m)$. Here $\lambda>0$, $|a|<1$, and
$\theta_m=2\pi\Omega m+\vartheta$, with irrational $\Omega$.
The bond modulation permits arbitrarily weak links, in contrast
to the bounded onsite modulation. Both models are reciprocal,
without the nonreciprocal effects associated with asymmetric
hopping~\cite{jiang2019interplay,wang2026analytical} or disordered
imaginary gauge fields~\cite{nan2026anomalous}. Their relation
to hidden dualities and quasiperiodic localization provides
a natural starting point for the cell reduction
~\cite{hu2025hidden,goncalves2022hidden}.

Propagation through the clean sites can be expressed in terms
of Chebyshev polynomials,
$\U_j=U_j(z/2)$ and $\epsilon_j=2T_j(z/2)$.
The leading Fourier harmonics of the reduced cell matrices
then define two polynomial maps,
\begin{align}
 F_b(z)&=\lambda\U_{\kappa-2},\notag\\
 F_s(z)&=a\epsilon_\kappa+
 \lambda e^{i\gamma}\U_{\kappa-1}.
 \label{eq:maps}
\end{align}
Although the bond phase $\chi$ does not enter the leading
modulus, it remains relevant to the complex spectrum.
The two models are described by a common Lyapunov bound
\begin{equation}
 L_\nu(z)\geq g_\nu(z)
 =\frac{1}{\kappa}G_{D_\nu}(F_\nu(z)),
 \qquad
 \mathcal C_\nu=F_\nu^{-1}(\partial D_\nu),
 \label{eq:green}
\end{equation}
where $G_D$ is the exterior Green function, extended by zero
inside its target domain. The targets are the unit disk $D_b$
and the ellipse $D_s$ with semiaxes $2$ and
$2\sqrt{1-a^2}$. We refer to $\mathcal C_\nu$ as a mobility
contour. For the bond model, the bound is saturated on the
infinite-chain spectrum $\Sigma_b$:
$L_b(z)=\kappa^{-1}[\ln|F_b(z)|]_+$, including the zeros
of $F_b$ (End Matter). For onsite modulation, equality
requires the additional conditions specified in the SM.
Thus, a mobility contour characterizes a localization threshold
only when its relation to the spectral support and the
Lyapunov exponent is established.

\begin{figure*}[t]
\centering
\includegraphics[width=.92\linewidth]{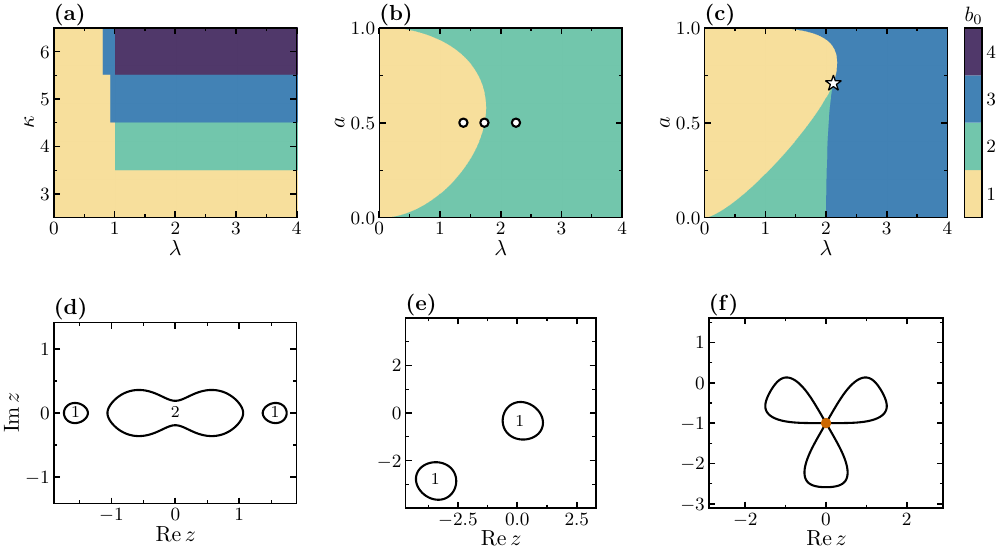}
\caption{Polynomial topology of the mobility contours.
(a) Bond modulation for periods $\kappa=3$--$6$.
(b),(c) Onsite modulation for $(\kappa,\gamma)=(2,\pi/4)$
and $(3,\pi/2)$, respectively. The color scale gives the
number $b_0$ of connected contour components. Circles
indicate the parameters used in Fig.~\ref{fig:spectra}(d)--(f),
and the star marks the cubic contact. (d) Covering degrees
for the $\kappa=6$ bond model at $\lambda=0.9$.
(e) Covering degrees for the onsite configuration in
Fig.~\ref{fig:spectra}(f). (f) Three contour lobes meet
at the cubic contact $z=-i$.}
\label{fig:topology}
\end{figure*}

Figure~\ref{fig:topology} summarizes the polynomial topology
of the two models. The critical values of $F_\nu$ determine
when connected components merge or split, while their local
multiplicities determine the corresponding changes in
covering degree. This classification is independent of
whether the enclosed regions contain eigenvalues.

To distinguish geometric connectivity from spectral occupation,
Fig.~\ref{fig:spectra} compares the full spectra of the two
quadratic maps. Each normalized right eigenstate is colored
by its participation exponent
\begin{equation}
 \Gamma_L=-\frac{\ln I_2}{\ln L},
 \qquad
 I_2=\sum_n|\psi_n|^4,
 \qquad L=\kappa M.
\end{equation}
Larger values indicate broader spatial participation, although
a single system size cannot establish multifractal scaling
or distinguish all intermediate phases
~\cite{backer2019multifractal,yao2019critical,li2016quantum,li2020mobility}.
Both contours split into two loops, but their spectral
occupations differ. In particular, the lower onsite loop
in Fig.~\ref{fig:spectra}(f) contains no eigenvalues, whereas
the upper loop encloses 1597 of the 5168 eigenvalues.
This distinction motivates the separate analysis of
polynomial reconnections and spectral accessibility below.

\emph{Topological reconnections of mobility contours.---} Consider a polynomial $F$ of degree $d>0$ with no critical value on
$\partial D$. Each connected component $K_j$ of $F^{-1}(D)$ is a topological disk with covering degree $W_j$, which counts the
preimages of any interior point of $D$ with multiplicity, satisfying $\sum_j W_j=d$. Unlike Hamiltonian topological invariants
in quasiperiodic chains~\cite{jiang2021non,zeng2020topological,liu2015localization,kraus2012topological,ganeshan2013topological}
and non-Hermitian bands~\cite{gong2018topological,kawabata2019symmetry,bergholtz2021exceptional}, these integers characterize
the polynomial covering structure. In particular, reciprocity forces the flux-induced point-gap winding to vanish (SM),
distinguishing contour reconnections from the topology underlying non-Hermitian skin effects
~\cite{okuma2020topological,yokomizo2019non,yao2018edge,chen2026interplay}. The Riemann--Hurwitz formula
~\cite{ebenfelt2011two,epstein2020lemniscate} gives the number of connected contours,
\begin{equation}
 b_0=d-\sum_{c:\,F'(c)=0}(m_c-1)\ind_{F(c)\in D^\circ},
 \label{eq:count}
\end{equation}
where $m_c$ is the local degree of $F$ at the critical point $c$. At fixed polynomial degree, a critical value leaving $D$
increases the contour count by $m_c-1$, whereas an entering value decreases it by the same amount. The total change in
connectivity is therefore determined by the local degrees of all crossing critical points.

For bond modulation, $d=\kappa-2$, and reflection symmetry pairs the off-center stationary points of $F_b$. For $\kappa=5$,
the two quadratic contacts at $c=\pm\sqrt{2/3}$ occur simultaneously at $\lambda_c=3\sqrt6/8$, producing a splitting from
one loop to three. For $\kappa=6$, the paired splitting at $\lambda=4/5$ leaves a central component of covering degree two,
which subsequently splits at $\lambda=1$ [Figs.~\ref{fig:topology}(a) and \ref{fig:topology}(d)]. More generally, odd mosaic
periods admit only paired reconnections, whereas even periods $\kappa\geq4$ exhibit an additional central reconnection.
This parity dependence originates from the stationary values of the Chebyshev polynomial and is independent of the hopping
phase $\chi$. It is distinct from the mechanisms underlying multiple mobility edges and gap-protected resonances in other
mosaic chains~\cite{xia2025coexistence,longhi2024resonances}.

For onsite modulation, the polynomial degree is $d=\kappa$ for $a\neq0$ and $d=\kappa-1$ for $a=0$, with constant maps treated
separately in the SM. For $\kappa=2$, the critical point $c=-\lambda e^{i\gamma}/(2a)$ has critical value
$-2a-\lambda^2e^{2i\gamma}/(4a)$. At $\gamma=\pi/4$ and $a>0$, its crossing of the target ellipse gives
$\lambda_c^2=8a(1-a^2)$. The nonmonotonic threshold produces a reentrant sequence of contour connectivities,
$2\to1\to2$, as $a$ increases from $0^+$ to $1^-$ at fixed $0<\lambda^2<16/(3\sqrt3)$
[Fig.~\ref{fig:topology}(b)]. Unlike reentrant localization transitions
~\cite{jiang2021mobility,wang2025reentrantdynamics,wang2026resurgent,qi2023multiple}, this reentrance is a geometric property
of the mobility contours and does not by itself establish successive localization transitions of spectral states.

A different reconnection mechanism emerges for $\kappa=3$ and $\gamma=\pi/2$. Introducing $t=\lambda/(3a)$ and $u=z+it$
for $a>0$, the onsite polynomial reduces to
\begin{equation}
 F_s/a=u^3+3(t^2-1)u-2it^3.
 \label{eq:cubic}
\end{equation}
For fixed $t<1$, the two critical points $u_\pm=\pm\sqrt{1-t^2}$ reach the target boundary simultaneously as $a$ increases.
For $t>1$, their critical values cross separately, producing an intermediate two-loop region whose width vanishes as
$\Delta a\sim2(t-1)^{3/2}$ when $t\downarrow1$. At $(\lambda,a)=(3/\sqrt2,1/\sqrt2)$, the two critical points coalesce
at $c=-i$, forming a contact of local degree three [Figs.~\ref{fig:topology}(c) and \ref{fig:topology}(f)]. Along
$\lambda=3a$, this single cubic contact produces the same $1\to3$ splitting as the two quadratic bond contacts.
The global contour count thus cannot distinguish these two reconnection mechanisms, whereas their different local
degrees give rise to distinct directional scaling laws, as shown below.

\emph{Directional scaling and spectral accessibility.---} At a regular point of a mobility contour, the Lyapunov bound grows
linearly along the outward normal. At a reconnection, however, the vanishing derivative of the polynomial map leads to
higher-order directional scaling, complementing structural constraints on the positions of mobility edges
~\cite{lee2026structural}. To characterize this behavior, we introduce a local analytic function $h_D$ whose real part
continues the exterior Green function across the target boundary. Since $h_D'$ is nonzero on $\partial D$, near a contact
$c$ of local degree $m$, with $\delta=re^{i\theta}$, we obtain
\begin{equation}
 \kappa g_\nu(c+\delta)=r^m[\Re(B_m e^{im\theta})+O(r)]_+,
 \label{eq:direction}
\end{equation}
where $B_m=h_D'(F(c))F^{(m)}(c)/m!$. Thus, a contact whose critical value leaves the target domain contributes $m-1$
additional loops and produces an $m$th-order onset along generic exterior directions. The $2m$ zeros of the angular
factor define the tangent rays, along which higher-order terms govern the scaling. If the first surviving term is positive
and of order $p>m$, an angular deviation $\eta$ restores a contribution of order $\eta r^m$, yielding a directional
crossover at $|\eta|\sim r^{p-m}$.

\begin{figure}[!t]
\centering
\includegraphics[width=\linewidth]{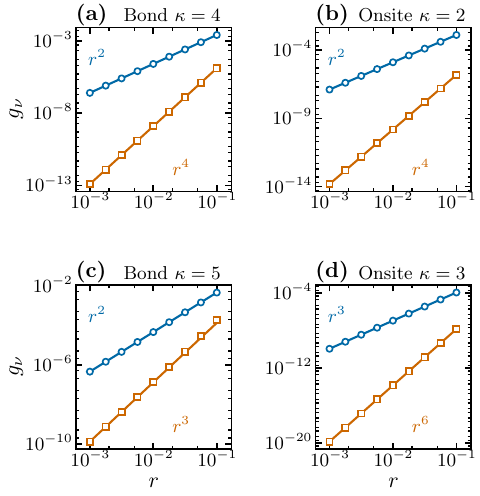}
\caption{Directional scaling of the Lyapunov bound at (a) the central bond contact, (b) the quadratic onsite contact,
(c) the positive off-center bond contact, and (d) the cubic onsite contact. Circles and squares represent direct
evaluations of $g_\nu$ along generic exterior and selected tangent rays, respectively. Lines indicate the analytical
asymptotic power laws.}
\label{fig:rays}
\end{figure}

The local degree distinguishes reconnections with identical changes in global connectivity. At the central bond and
quadratic onsite contacts in Fig.~\ref{fig:spectra}, the polynomial maps are even about their respective contact energies,
eliminating odd-order contributions. Along the tangent rays, the leading quartic coefficients are $1/8$ and
$2\sqrt3/225$, respectively [Figs.~\ref{fig:rays}(a) and \ref{fig:rays}(b)]. In contrast, at the positive $\kappa=5$
bond contact, the cubic term survives along $\theta=\pi/4$, giving $g_b\sim3\sqrt3 r^3/40$. At the cubic onsite contact,
$F_s(-i+\delta)=a_*(\delta^3-2i)$ with $a_*=1/\sqrt2$, the leading cubic contribution vanishes along all six tangent
rays $\theta=j\pi/3$, yielding $g_s\sim a_*^3r^6/24$. Consequently, the two mechanisms producing the same $1\to3$
splitting exhibit distinct generic powers, higher-order tangent scaling, and angular crossover widths of $O(r)$
and $O(r^3)$, respectively [Figs.~\ref{fig:rays}(c) and \ref{fig:rays}(d)].

The geometric scaling laws acquire physical significance only when the corresponding energies are spectrally accessible.
For the quadratic onsite model, the imaginary part of the potential confines the spectrum to a horizontal strip, excluding
the contact by a distance $\Delta=\lambda|\sin\gamma|(1-|a|)/[2|a|(1+|a|)]$ for $0<|a|<1$ and $\sin\gamma\neq0$.
Although the cubic contact lies within its corresponding strip, elimination of the clean dimers yields strictly positive
lower bounds on the minimum modulus of $H_s+iI$ and its adjoint (End Matter). Both onsite contacts therefore possess
open neighborhoods free of spectrum, demonstrating that mobility-contour reconnections need not correspond to
localization transitions of spectral states. The quadratic exclusion can also be probed through impedance measurements
in a passive circuit~\cite{lee2018topolectrical} (SM).

\begin{figure}[!t]
\centering
\includegraphics[width=\linewidth]{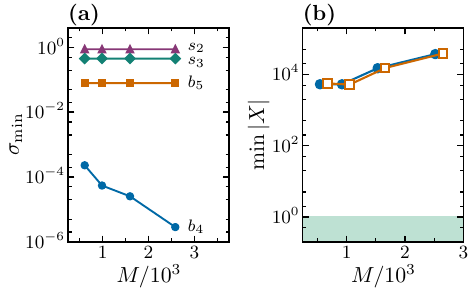}
\caption{Spectral accessibility of mobility-contour reconnections. (a) Smallest singular value of $H_\nu-cI$ for
irrational-frequency rings, with subscripts indicating $\kappa$. (b) Minimum $|X|$ among 24 eigenvalues near zero
for each ring, calculated using the fixed irrational frequency (circles) and Fibonacci approximants (squares).
The symbols are horizontally displaced for clarity. The shaded region indicates $|X|\leq1$. All calculations use
$\vartheta=0$.}
\label{fig:accessibility}
\end{figure}

In contrast, the central bond contact belongs to the infinite-chain spectrum $\Sigma_b$ for every even $\kappa\geq4$
at $\lambda=1$. At zero energy, the two sublattices decouple and the cell multiplier has zero mean logarithmic modulus.
Spectral inclusion follows by constructing approximate eigenvectors from a subexponential solution and using the
covariance of the infinite operator family~\cite{wang2024isospectrum,beckus2018note} (SM). To examine finite-size spectral
accessibility, we compare irrational-frequency rings and rational approximants
~\cite{borgnia2022rational,goncalves2023renormalization}, since finite spectra, even when resolving fine spectral
structures~\cite{wang2024non}, cannot establish infinite-chain spectral inclusion. For $\kappa=4$, the smallest singular
value decreases from $2.31\times10^{-4}$ to $2.84\times10^{-6}$ as $M$ increases from 610 to 2584
[Fig.~\ref{fig:accessibility}(a)]. By contrast, the value at the off-center bond contact remains near $0.0795$,
although this finite-size observation alone does not establish a spectral gap in the infinite chain.

Spectral inclusion alone does not guarantee that higher-order directional scaling can be realized. For $\kappa=4$,
$\lambda=1$, and $z=re^{i\theta}\in\Sigma_b\setminus\{0\}$, the exact spectral Lyapunov exponent satisfies
\begin{equation}
 8L_b(z)=[\ln(1+r^4(1-X))]_+,\qquad
 X=\frac{2\cos(2\theta)}{r^2}.
 \label{eq:sample}
\end{equation}
Consequently, along a spectral sequence approaching zero, $L_b/r^4\to C>0$ if and only if $X\to1-8C$.
Recovering the diagonal coefficient $C=1/8$ therefore requires angular deviations of $o(r^2)$ from a diagonal ray.
Among the 192 finite-ring eigenvalues examined, the smallest $|X|$ is approximately 5184
[Fig.~\ref{fig:accessibility}(b)], well outside the angular window associated with quartic scaling. Unlike bulk
correspondence~\cite{borgnia2023localization} or self-consistent mobility-edge criteria~\cite{duthie2021self}, this
criterion constrains the spectral approach to an analytically specified threshold. Whether an infinite-chain spectral
sequence realizes the quartic law remains open.

\emph{Conclusion.---} We have developed a unified polynomial framework for the topology and directional scaling of complex
mobility contours in non-Hermitian mosaic quasicrystals with bond and onsite modulations. The local degree of each contact
determines both its contribution to contour connectivity and the generic directional scaling of the Lyapunov bound. Identical
changes in global connectivity can therefore arise from distinct local reconnection mechanisms and exhibit different higher-order
scaling laws. We further show that the quadratic and cubic onsite contacts considered here are excluded from the spectrum,
whereas the central bond contact belongs to it. For the latter, an exact angular criterion determines the conditions under which
spectral sequences recover quartic Lyapunov scaling. Our results connect mobility-contour topology with directional localization
scaling while clarifying the constraints imposed by spectral support.

\section*{Acknowledgments}
This work was supported by the National Natural Science Foundation of China (Grant Nos.~12505017, 12674355, 12504343 and 12605047) and
Beijing National Laboratory for Condensed Matter Physics (2025BNLCMPKF017). We used OpenAI's ChatGPT (GPT-6.2 and GPT-6.3) for
language polishing, figure refinement, formula checking, and numerical coding assistance. The authors take full responsibility for the
content and conclusions.
% \clearpage
\bibliography{Localization}
% \clearpage
\section*{End Matter}

\emph{Cell reduction and Lyapunov bounds.---} To derive the polynomial maps and the unified Lyapunov bound in
Eqs.~\eqref{eq:maps} and \eqref{eq:green}, we introduce the transfer matrix
$A=\left(\begin{smallmatrix}z&-1\\1&0\end{smallmatrix}\right)$, which satisfies $(A^j)_{11}=\U_j$ and
$\mathrm{tr}\,A^\kappa=\epsilon_\kappa$. For bond modulation, combining the transfer matrices of the two sites adjacent
to a modulated bond $v=2\lambda e^{i\chi}\cos\theta$ gives the regularized cell matrix
\begin{equation}
 B_b=vT_b=
 \begin{pmatrix}
 z^2-v^2&-z\\
 z&-1
 \end{pmatrix}A^{\kappa-2}.
\end{equation}
For onsite modulation, eliminating the clean sites between successive modulated sites yields an effective equation for
$u_m=\psi_{m\kappa}$,
\begin{equation}
 u_{m+1}+u_{m-1}
 =\frac{\epsilon_\kappa-F_s\cos\theta_m}
 {1-a\cos\theta_m}u_m.
\end{equation}
This reduction applies when $\U_{\kappa-1}\neq0$. At the zeros of $\U_{\kappa-1}$, the original cell matrix becomes
triangular and its Lyapunov exponent vanishes (SM). Otherwise, multiplying the reduced transfer matrix by
$1-a\cos\theta_m$ defines the analytic cell matrix $B_s$.

Let $\mathcal L_\nu(y)$ denote the top Lyapunov exponent per cell of the complexified matrix $B_\nu(\theta+iy)$, where
$y$ is measured in radians. We define $R_a=1+\sqrt{1-a^2}$ and denote by $\rho_a(p)$ the larger root modulus of
$w^2-pw+a^2=0$. When the corresponding leading spectral radius is nonzero, the leading Fourier matrices yield
\begin{align}
 \mathcal L_b(y)&=2y+\ln|\lambda F_b|+o(1),\notag\\
 \mathcal L_s(y)&=y+\ln[\rho_a(F_s)/2]+o(1)
\end{align}
as $y\to+\infty$. Convexity of $\mathcal L_\nu(y)$ bounds its value at $y=0$ from below by the corresponding
asymptotic intercept. Subtracting the scalar logarithmic means $\ln\lambda$ and $\ln(R_a/2)$, respectively, and using
the nonnegativity of the physical Lyapunov exponent gives Eq.~\eqref{eq:green}. A vanishing leading spectral radius
yields the trivial lower bound. In particular, the exterior Green functions of the two target domains are
$G_{D_b}(p)=[\ln|p|]_+$ and $G_{D_s}(p)=[\ln(\rho_a(p)/R_a)]_+$, where the latter follows from the conformal map
$p=w+a^2/w$ taking $|w|=R_a$ onto the target ellipse. The different microscopic modulations thus lead to a common
polynomial representation of their Lyapunov bounds.

\emph{Saturation on the bond spectrum.---} We next establish the equality between the Lyapunov bound and the physical
Lyapunov exponent on the infinite bond spectrum $\Sigma_b$. By the determinant formula, the sum of the two cell
exponents of $B_b$ is $2\ln\lambda+2|y|$. A positive physical exponent $L_b$ therefore implies a Lyapunov gap at
$y=0$. Introducing $K=\mathrm{diag}(1,-1)A^{\kappa-2}$, we obtain $B_b^T=KB_bK^{-1}$. Reversing the phase orbit
and transposing the matrix product establishes the evenness of $\mathcal L_b(y)$ despite the complex hopping.
Since $B_b$ is $\pi$ periodic, its normalized base frequency is $2\Omega$ and the normalized imaginary shift is
$y/\pi$. Within a positive Lyapunov gap, analytic regularity at sufficiently small nonzero heights implies domination,
with the slopes of $\mathcal L_b(y)$ quantized in even integers~\cite{avila2014complex}.

Domination at $y=0$ would imply invertibility of $H_b-zI$. To see this, the unstable expansion of $B_b$ is uniform,
while truncating $\ln|v|$ from below gives a uniform upper bound $\ln\lambda+o(1)$ for its orbit averages. On orbits
avoiding zeros of $v$, division by the scalar factor therefore yields exponential expansion for $T_b$. Its unit
determinant and the transversality of the invariant directions imply exponential contraction along the stable
direction. Reconstructing each cell from two amplitudes on a clean bond gives a uniformly bounded Green operator
without division by arbitrarily weak bonds. Norm continuity extends invertibility to phases containing a zero bond
(see the SM for details).

For $z\in\Sigma_b$, a vanishing initial slope in the presence of a positive Lyapunov gap would imply regularity
and hence domination, contradicting spectral inclusion. When $F_b\neq0$, convexity and the asymptotic slope of two
therefore force the slope to remain two throughout $y>0$, fixing the intercept at $\ln|\lambda F_b|$. When $F_b=0$,
diagonal balancing bounds the asymptotic slope by one, excluding a positive physical exponent. Together with the
lower bound derived above, these arguments establish
\begin{equation}
 L_b(z)=\frac{1}{\kappa}[\ln|F_b(z)|]_+,
 \qquad z\in\Sigma_b,
\end{equation}
including the zeros of $F_b$. This spectral identity provides the basis for the exact angular criterion discussed
in the Letter.

\emph{Counting and directional powers.---} The contour-counting formula in Eq.~\eqref{eq:count} follows from the
topology of polynomial preimages. A bounded hole in $F^{-1}(D)$ would support a positive harmonic function
$G_D\circ F$ vanishing on its boundary, which is excluded by the maximum principle. At a regular level, each
connected component is therefore a topological disk. For a component of covering degree $W_j$, the Riemann--Hurwitz
formula gives a total ramification of $W_j-1$. Summing over all components yields Eq.~\eqref{eq:count}.

For bond modulation, the reconnection thresholds follow directly from the stationary values of the Chebyshev
polynomial. Writing $\U_d(2\cos q)=\sin[(d+1)q]/\sin q$ and imposing the stationary-point condition at
$c=2\cos q$, we obtain
\begin{equation}
 \lambda_c^2
 =1-\left[1-(d+1)^{-2}\right]\frac{c^2}{4},
 \qquad d=\kappa-2.
\end{equation}
The reflection symmetry of $\U_d$ pairs the off-center stationary points, while the additional stationary point
at $c=0$ for even $d\geq2$ gives the central reconnection at $\lambda_c=1$. This accounts for the parity-dependent
contour reconnections in Fig.~\ref{fig:topology}(a).

The local degree governing the change in contour count also determines the leading directional power through the
first nonzero coefficient of $h_D\circ F$, as expressed in Eq.~\eqref{eq:direction}. For the target ellipse, let
$p_c=F(c)$ and define $D_c=w_c-a^2/w_c$, where $|w_c|=R_a$ and $p_c=w_c+a^2/w_c$. Implicit differentiation gives
$h_D'=1/D_c$ and $h_D''=-p_c/D_c^3$. For the quadratic and cubic onsite contacts considered in the Letter, the
local polynomial takes the form $F(c+\delta)=p_c+a\delta^m$. Along each tangent ray, the first-order contribution
in $\delta^m$ is purely imaginary, and the second-order contribution yields
\begin{equation}
 g_s\sim\frac{|a/D_c|^2}{2\kappa}
 \Re\left(\frac{p_c}{D_c}\right)r^{2m}.
\end{equation}
The real factor is strictly positive because $R_a>|a|$. This expression gives the quartic and sixth-order
directional powers at the quadratic and cubic onsite contacts, respectively, in Fig.~\ref{fig:rays}.

For the central $\kappa=4$ bond contact at $\lambda=1$, the exact spectral identity and
$|1-z^2|^2=1-2r^2\cos(2\theta)+r^4$ give Eq.~\eqref{eq:sample}. Along a spectral sequence approaching $z=0$,
if $L_b/r^4\to C>0$, the logarithm in Eq.~\eqref{eq:sample} is eventually positive, and hence
$1-X=(e^{8L_b}-1)/r^4\to8C$. Conversely, if $X\to1-8C$ with $C>0$, expansion of the logarithm gives
$L_b/r^4\to C$. This establishes the necessary and sufficient angular condition for quartic Lyapunov scaling
along spectral sequences.

\emph{Spectral exclusion.---} To distinguish geometric reconnections from spectrally accessible localization
thresholds, we establish resolvent bounds for the two onsite contacts considered in the Letter. Writing
$H_s=H_0+e^{i\gamma}D$, where $H_0$ is the Hermitian hopping operator and $D$ is a real diagonal operator, we have
$-\lambda/(1+a)\leq D\leq\lambda/(1-a)$. The imaginary numerical range of $H_s$ is therefore confined to the
interval determined by these endpoints multiplied by $\sin\gamma$.

For the quadratic onsite contact, comparison with the imaginary part of the contact energy gives the separation
$\Delta$ stated in the Letter. Within the disk $|z-c|<\Delta$, the signed imaginary quadratic form bounds both
$H_s-zI$ and its adjoint from below by $\Delta-|z-c|$. Their ranges are closed, and the adjoint bound implies
that the range of $H_s-zI$ is dense. Consequently, $H_s-zI$ is invertible and satisfies
\begin{equation}
 \|(H_s-zI)^{-1}\|
 \leq\frac{1}{\Delta-|z-c|}.
\end{equation}
The quadratic contact thus lies in an open neighborhood disjoint from the spectrum.

For the cubic onsite contact at $c=-i$, the numerical-range argument alone is insufficient. Eliminating the clean
dimers in $H_s+iI$, whose inverses have diagonal entries $-i/2$ and norm $1/\sqrt2$, gives an effective Schur
complement on the modulated sites. Its imaginary part is bounded from below by
$\beta=2-3a_*/(1+a_*)>0$, with $a_*=1/\sqrt2$. Both triangular factors in the block elimination have inverse
norms bounded by $\varphi=(1+\sqrt5)/2$ (SM). The resulting lower bounds on the minimum moduli of $H_s+iI$
and its adjoint give an exclusion radius $\beta/\varphi^2$ for both finite rings and the infinite chain.
These phase-independent estimates establish the spectral exclusion of both onsite contacts, despite their
distinct polynomial reconnection mechanisms and directional scaling laws.

\end{document}